\documentclass{elsarticle}

\usepackage{graphicx} 
\usepackage{geometry} 
\usepackage{natbib}
\usepackage{tabularx}

\usepackage[dvipsnames]{xcolor}
\usepackage{tikz}

\usepackage{lineno}

\usepackage{placeins}

\usepackage{subcaption}
\definecolor{femalecolor}{HTML}{58D1A9}
\definecolor{malecolor}{HTML}{8D6BC7}

\usepackage{amsmath}
\usepackage{url}

\begin{document}

\begin{frontmatter}
\title{Gender Patterns of Doctoral Advisorship in Mathematics}

\author[01,03]{Dongna Chen}
\ead{dongna.chen@umu.se}

\author[01]{Gerold Jäger}
\ead{gerold.jager@umu.se}

\author[02]{Helena Pettersson}
\ead{helena.pettersson@umu.se}

\author[01]{Lars-Daniel Öhman}
\ead{lars-daniel.ohman@umu.se}

\address[01] {Department of Mathematics and Mathematical Statistics,\\ Ume\aa~University, 901 87, Ume\aa, Sweden}

\address[02] {Department of Culture and Media,\\ Ume\aa~University, 901 87, Ume\aa, Sweden}

\address[03] {Ume\aa~Centre for Gender Studies,\\ Ume\aa~University, 901 87, Ume\aa, Sweden}

\tnotetext[t1]{All authors contributed equally to this work and are listed in alphabetical order by surname.}

\begin{abstract}
   Women remain under-represented in mathematics, but it is less clear how this imbalance is passed on through doctoral advisorship. 
   This study examines gender patterns in doctoral advisorship in mathematics through network analysis of the Mathematics Genealogy Project, a database of doctoral degree recipients and their advisors. 
   We analyze the largest connected network of advisor-advisees in the database, which consists of 282,006 degree recipients and 331,142 advisor-advisee relationships. 
   Furthermore, we examine trends from 1950 to 2020 and infer gender from first names using a name-based gender-identification tool.
   Although women's participation has increased steadily from 4.82\% in 1960 to 25.06\% by 2020, significant gender imbalances persist. 
   Representation varies considerably across mathematical subfields, ranging from 7.70\% to 43.20\%, and most subfields fall between 15\% and 20\%. 
   Across most of the geographical regions, the share of women is close to the overall share, but some regions with few recorded degree recipients in the database show a much higher share of women.
   A central finding is gender homophily in doctoral advisorship. Advisors advising students of their own gender are more often than the gender composition of their subfield would predict.
   This tendency has stopped growing since the 1970s, even though women's participation kept increasing.
   A limited pool of female advisors in many subfields may help explain this phenomenon.
   Together, these findings suggest that gender imbalances in mathematics are partly self-reinforcing through advisorship networks. 
   
\end{abstract}


\end{frontmatter}

\section{Introduction}

As a scientific field, STEM (science, technology, engineering, and mathematics) has been problematized from a gender perspective, with research documenting a persistent gender discrepancy. Women's participation in mathematics has risen steadily over the past six decades, and the number of doctorates has increased. However, mathematics remains a male-dominated field, and the imbalance persists at every stage of the academic pipeline ~\cite{gonsalves2016masculinities, mihaljevic2016effect,rua2026more}. Why does this imbalance persist despite the increasing number of women earning doctorates, and to what extent do self-perpetuating mechanisms contribute to its persistence?

Research on the academic career path shows that this imbalance is not confined to a single stage. Mihaljević-Brandt et al.~\cite{mihaljevic2016effect} analyzed mathematicians' academic output and found significant differences between male and female researchers, suggesting that women continue to face structural disadvantages in mathematical academic careers. Rua-Gomez et al.~\cite{rua2026more} further argue that gender gaps in STEM academia accumulate across career stages and that low retention of women at senior levels deters junior female researchers from pursuing academic careers. This phenomenon is commonly described as the leaky pipeline or, more precisely, systemic exclusion. These barriers differ by stage, so understanding how the imbalance is sustained requires examining specific points along the path.

Doctoral advisorship plays a particularly important role in shaping researchers' career trajectories, and the gender of the advisor has been shown to matter. Advisors shape their students' training, publications, and chances of an academic career, and the advisor's gender matters. Female students with female advisors are more likely to become faculty members~\cite{gaule2018advisor, ma2025does}. If the number of female advisors is small, and if advisors tend to advise students of their own gender, then the imbalance among advisors can feed back into the imbalance among new doctorates. However, the structure of gender in doctoral advisorship networks in mathematics remains underexplored.

This study addresses this gap by examining gender patterns in doctoral advisorship in mathematics through network analysis of the Mathematics Genealogy Project~\cite{wmgp2026}, a comprehensive database covering over 300,000 degree recipients in a single lineage network spanning centuries. Our analysis mostly focuses on doctoral degrees awarded between 1950 and 2020. Specifically, we ask three research questions:
\begin{itemize}
    \item \textbf{RQ1}: How does women's representation vary across mathematical subfields and geographic regions?
    \item \textbf{RQ2}: How does women's representation among doctoral advisors compare with their representation among degree recipients over time?
    \item \textbf{RQ3}: To what extent do female and male advisors advise students of the same gender at rates exceeding those expected from the gender composition of their subfields?
    
\end{itemize}

Our main findings are as follows. Women's share of doctoral degree recipients rose from 4.82\% in 1960 to 25.06\% in 2020, but their share of advisors reached only about 18\%. Female advisors advise more female students than their subfields' gender composition predicts, yet this excess has been stable since the 1970s even as women's participation continued to grow. Subfields with more women show a smaller gap between women's and men's rates of becoming advisors. Together, these results indicate that advisorship networks are one channel through which the gender imbalance in mathematics is sustained.

{\bf Related work}

{\bf Gender imbalance in career retention and academic output:}
Despite a steady increase in the number of women graduating with doctoral degrees in mathematics, systematic gender imbalances in the field persist. Mihaljević-Brandt et al.~\cite{mihaljevic2016effect} analyzed the academic output of 150,000 mathematicians using the zbMATH database and found significant differences between male and female researchers, suggesting that women continue to face structural disadvantages in mathematical academic careers. This imbalance is not limited to a single career stage. Rua-Gomez et al.~\cite{rua2026more} argued that gender gaps in STEM academia accumulate across the entire career pipeline, where low retention rates among women at senior levels act as a deterrent signal for junior female researchers considering an academic career. 

\textbf{Gender and doctoral advisorship:} Doctoral advisorship plays an
important role in shaping researchers' academic careers, and the gender of the
advisor has been proven to matter in this process. Gaule \& Piacentini
\cite{gaule2018advisor} studied a dataset of nearly 20,000 chemistry doctoral
students and their advisors in the United States, examining whether having a
same-gender advisor was associated with research output and the preference for staying in academia. Their results show that students supervised by a same-gender advisor tend to be more productive during their doctoral studies, and that female students supervised by a female advisor are more likely to go on to become faculty members. 
They suggest that the underrepresentation of women in faculty positions in
science and engineering may partly be driven by female students having limited
access to female advisors. This may also work in the other
direction. A smaller supply of female students together with a tendency among
female advisors to prefer female students can mean that fewer women progress
into an advisory role. Underrepresentation and limited access can thus reinforce
each other over time.

More recently, Ma et al.~\cite{ma2025does} analyzed data from 6,297 doctoral students at a top university in China, of whom 36.9\% were women. They found that while the share of female doctoral students at the university gradually increased from 33\% to 43\% over the past decade, female graduates were still less likely to obtain faculty positions at leading universities. Notably, having a female advisor significantly increased this likelihood, particularly in non-STEM fields. Female doctoral students supervised by female advisors also published more English-written papers and engaged in more collaborative research.

\textbf{Name-based gender identification:} 
In quantitative and bibliometric studies of gender-related research, an
individual’s name is considered the most reliable source for inferring gender
\cite{ holman2018gender, mihaljevic2016effect, nguyen2025mind}.
Mihaljević-Brandt et al.~\cite{mihaljevic2016effect} drew on an author name list
provided by Michael~\cite{micheal2008gender} in their study of mathematics
publications, successfully identifying the gender of 55\% of the authors.
In the following years, name-based gender identification tools have gained popularity in research due to their
efficiency, low cost, and ability to be applied retroactively to large
datasets. 
The most popular ones are 
Genderize.io~\cite{genderize2026}, Gender API~\cite{genderapi2026},
genderR~\cite{Mullen2021gender}, gender-guesser~\cite{genderguesser}, 
NameAPI~\cite{nameapi}, and NamSor~\cite{namsor}. 

Holman et al.~\cite{holman2018gender} used the PubMed and arXiv databases to estimate the gender gap across STEM disciplines, applying Genderize.io
to infer the gender of 36 million authors published over
the past 15 years, and confirmed that previously reported gender gaps vary
significantly across countries. 
VanHelene et al.~\cite{vanhelene2024inferring} compared the accuracy of Genderize.io, Gender API and genderR on a multinational dataset of
32,968 clinical trial authors, whose gender was already documented in the trial records, allowing the predicted labels to be evaluated against a verified ground truth. 
The results suggested that Genderize.io and Gender API performed similarly across the dataset, while genderR consistently underperformed. Genderize.io was found to be cheaper than Gender API, and more sensitive to inconsistent name formatting and the presence of diacritics. 
Santamaría \& Mihaljević~\cite{santamaria2018comparison} evaluated
Genderize.io, Gender API, gender-guesser, NameAPI, and NamSor.
They found that all tools struggled considerably with Asian names and classified datasets consisting mainly of Western names with higher accuracy.
Genderize.io and Gender API were also more sensitive to diacritic variations such as "Jose"/"José".
Apart from cultural differences, some names are inherently ambiguous or gender-neutral.
Regardless of cultural background, they do not convey clear
information about gender. This introduces an additional source of uncertainty, which no tool can eliminate.

In summary, Genderize.io is the tool with the best performance, and we will use it as the name-based gender identification tool in this research.

\textbf{Gender homophily}:
Gender homophily is the tendency to associate with persons of the same
gender. It has also been widely studied in STEM as a measure of gender equality and
occupational segregation across different fields. Nguyen et al.
\cite{nguyen2025mind} examined gender differences in scientific collaboration
and mentorship networks across six STEM disciplines. Using co-authorship data,
they constructed weighted collaboration networks and derived mentorship networks
by identifying senior researchers who co-published with early-career scholars.
Their results revealed pervasive gender homophily across all disciplines,
meaning that researchers tend to collaborate with and mentor others of the same
gender at rates well above chance. An analysis of success hierarchies further
revealed a glass ceiling effect for women across all fields: while women's
representation at lower levels broadly reflects their overall share in the
field, this proportion drops sharply at higher levels. Similarly, Torre et al.
\cite{torre2025uneven} analyzed Web of Science data from 1980 to 2019 and found
that gender homophily is most pronounced in male-dominated and gender-neutral
fields, while it is lowest in female-dominated fields.

\section{Materials and Methods}
\subsection{Mathematics Genealogy Project}
The primary data source for this study is the Mathematics Genealogy Project
(MGP)~\cite{wmgp2026}, a community-maintained database that compiles records of
doctoral degrees in mathematics and related fields~\cite{jackson2007mgp}.
Founded by Harry Coonce out of personal curiosity about his own academic lineage in 1996, the MGP has grown into a relatively comprehensive record of mathematical scholarship spanning over a millennium. 
The database includes historically significant figures such as Carl Friedrich Gauss, who has over 127,000 recorded academic descendants. 
He also advised Sophie Germain, the first female doctoral degree holder in mathematics, in 1830. MGP is still actively updating, and a substantial number of records are still being added or corrected every month.

Each entry in the MGP represents a mathematical doctorate degree recipient and records the recipient's name, the degree-granting institution, the year of graduation, 
their advisor(s) and advisee(s), the number of descendants, 
the title of the dissertation, and codes identifying mathematical subfields. 
The subfield codes recorded in the MGP follow the Mathematics Subject Classification (MSC). 
MSC is a hierarchical classification system jointly maintained by the American Mathematical Society (AMS) and zbMATH Open. 
First developed by the AMS in the late 1960s and revised approximately every ten years, the current version is MSC2020~\cite{msc2020}. 
The system organizes mathematics into three levels: 63 two-digit primary categories, 529 three-digit subcategories, and more specific five-digit topics. 
MGP retains only the two-digit primary classification, grouping degree recipients into broad fields such as Statistics, Mathematical Education, or Computer Science.

Unlike publication-based data sources, MGP does not collect records from public sources, and it relies on voluntary submissions.
This may create gaps or delays in coverage and may miss branches outside mathematics. 
Nevertheless, MGP is currently the most suitable resource for studying advisorship networks in mathematics.

\subsection{Name-based gender identification}
However, name records in the MGP are not always complete or consistent. In some cases, only initials are given, and in others, several given names are listed. 
In this study, we use the full given name as recorded, including both first and middle names, for gender inference. Records where only initials are provided are labeled as "unknown".
As motivated in the related work, we apply Genderize.io for this purpose.
Genderize.io is a web-based application programming interface (API) that predicts gender based on name frequency data collected from social media profiles across multiple countries.
For each name, Genderize.io returns a predicted gender (female or male) along with a probability score reflecting the confidence of the prediction. 
In this study, we assign a gender label only when the predicted probability meets or exceeds 0.90, and we label names below this threshold as "unknown". 
As a result, each degree recipient in the dataset is assigned one of three labels: female, male, or unknown.

However, Genderize.io (like other tools) has several limitations.

First, it has worse performance on names written in non-Latin scripts or following non-Western naming conventions. 
Particularly for Asian names, the prediction accuracy is notably lower~\cite{santamaria2018comparison,sebo2022accurate}. These tools rely mainly on Latin-language reference data, while transliteration obscures gender. For example, pinyin, the official system for writing Mandarin Chinese in the Latin alphabet, removes gender-indicating characters from Chinese names, so one spelling may refer to either a woman or a man~\cite{notmygender}.

Second, it has
been shown to exhibit a directional gender bias, tending to misclassify male
names as female more often~\cite{santamaria2018comparison}. The risk of false
positives is particularly pronounced for names that are common across genders or
that carry different gender associations in different cultures. Setting a
probability threshold reduces, but does not eliminate this risk. In our case, the
0.90 threshold reduces misclassification at the cost of leaving a proportion of
records unclassified. These limitations are reflected in a higher rate of
unknown labels among degree recipients from certain regions.

Third, it is limited to binary gender classification. It
predicts only female or male and does not account for non-binary, genderqueer,
or other gender identities. Gender data would ideally be collected through
self-identification, which would allow for a more inclusive and accurate
representation of gender diversity. In the context of large-scale historical
bibliometric data, however, self-identification is not feasible, and the binary
classification used here should be understood as a practical approximation
rather than a complete representation of gender.

\subsection{Research Data and Analytical Approach}
The research data in this study were collected from the MGP on 31 December 2024, when the database contained about 300,000 records dating back to the 11th century. 
Most records are from the United States (44.06\%), Canada (2.92\%), and nine Western European countries (Austria, Belgium, France, Germany, Ireland, Luxembourg, the Netherlands, Switzerland, and the United Kingdom; 31.81\%), which together account for 78.79\% of all records.
However, the coverage for the most recent years is comparatively lower, largely due to the delay between the time when a doctoral degree is awarded and when the corresponding record is 
added to the database, rather than an actual decline in the number of degree recipients.
Records from other regions and from earlier periods are fewer.

\begin{figure}[h!]
    \centering
    \begin{subfigure}{0.55\textwidth}
        \centering
        \includegraphics[width=\textwidth]{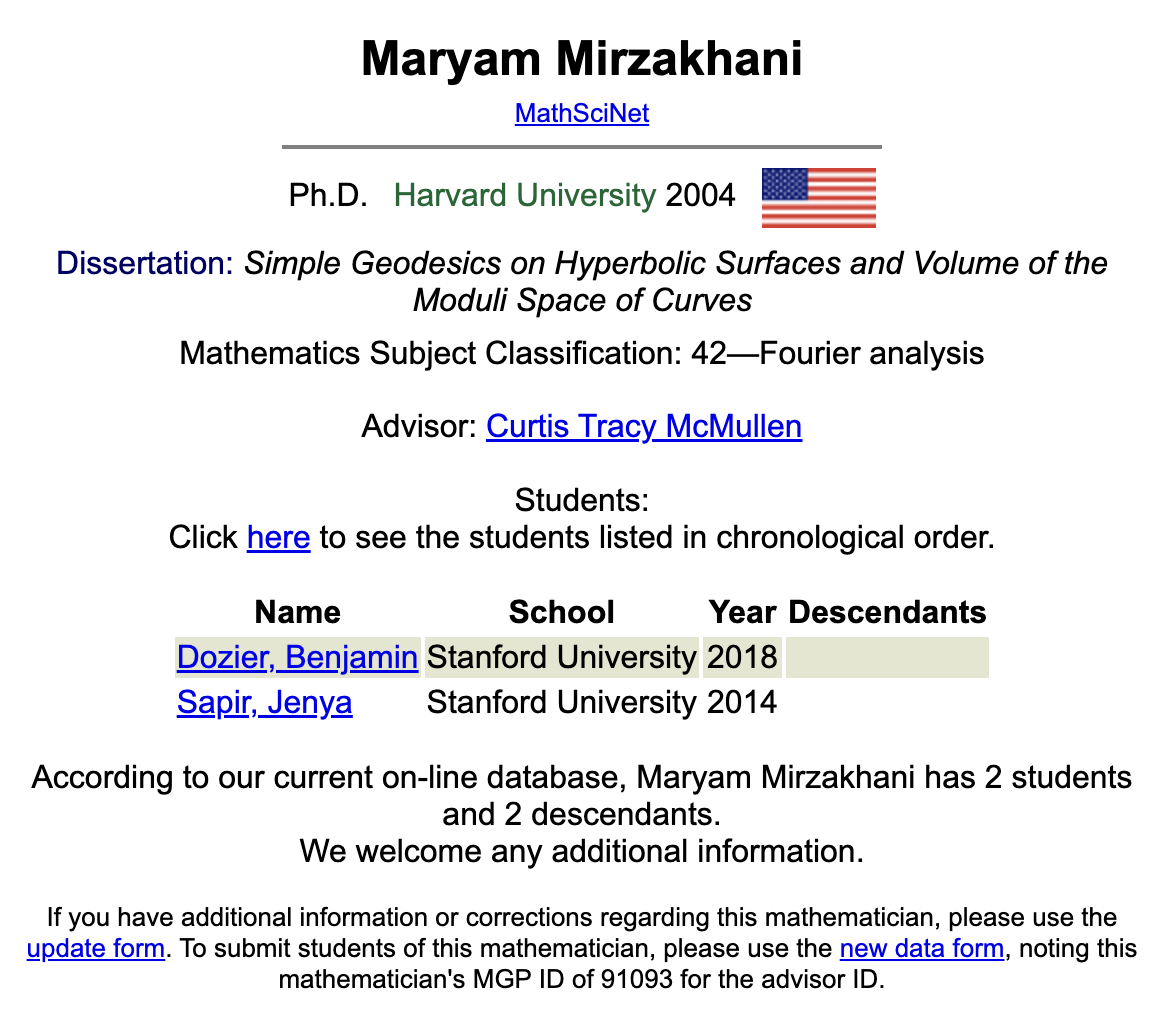}
        \caption{MGP entry for Maryam Mirzakhani.}
    \end{subfigure}
    \hfill
    \begin{subfigure}{0.40\textwidth}
        \centering
        \begin{tikzpicture}[
            node distance=1.5cm,
            every node/.style={circle, draw, minimum size=0.8cm, font=\small},
            edge/.style={->, thick}
        ]
            \node[fill=malecolor] (A) at (-1,1.5) {McMullen};
            \node[fill=malecolor] (B) at (-4,-1) { };
            \node[fill=femalecolor] (C) at (-1,-1) {Mirzakhani};
            \node[fill=malecolor] (D) at (-1,3) { };
            \node[fill=malecolor] (E) at (-2.5,-3) {Benjamin};
            \node[fill=femalecolor] (F) at (0.5,-3) {Jenya};

            \draw[edge] (A) -- (C);
            \draw[edge] (D) -- (A);
            \draw[edge] (C) -- (E);
            \draw[edge] (C) -- (F);
            \draw[edge] (B) -- (E);
        \end{tikzpicture}
        \caption{Corresponding ego-network of Maryam Mirzakhani.}
    \end{subfigure}
    \caption{\textbf{An example MGP entry and its corresponding ego-network.} The entry shows Maryam Mirzakhani, the first woman to receive the Fields Medal in 2014. In the \textit{ego-network}, each node represents a degree recipient, and each directed edge points from advisor to advisee. Green nodes represent female degree recipients, and purple nodes represent male degree recipients.}
    \label{fig:mgp_example}
\end{figure}

We model the advisor-advisee relationships as a \textit{network}. In these networks, each degree recipient is represented as a \textit{node}, and each advisor-advisee relationship is represented as a \textit{directed edge} pointing from advisor to advisee (Fig \ref{fig:mgp_example}). 
The resulting network consists of multiple \textit{connected components}, that is, \textit{sets} of nodes linked to each other but disconnected from the rest of the network. 
For this study, we focus on the largest connected component, which includes 92.4\% of all recorded advisorships and consists of 282,006 nodes and 331,142 directed edges. 
This single massive connected component suggests that
mathematical research is, to a large extent, a collective activity based on a
shared academic heritage. Other \textit{subgraphs}, 
i.e., substructures which are 
disconnected from
the main component, may appear as separate lineages simply because records of
advisorships are missing or are incomplete. As all the small components have fewer
than $80$ nodes, 
they tend to contain too
few degree recipients with identifiable gender labels to support meaningful
gender-based analysis.
Thus, we exclude them from the analysis.

All analyses use the largest connected component. Overall distributions (each degree recipient's gender, subfields, and advisors) are based on all available records. 
Temporal trend analyses cover 1950–2020, excluding pre-1950 records, which accounted only for 4.85\% of the data (4.51\% male, 0.26\% female, and 0.08\% unknown). 
We exclude records after 2020 because incomplete data from reporting delays make the analysis unreliable.

Homophily generally means the tendency to associate with similar
others (see Related Work). In this study, we use gender homophily in advisorship
to describe the tendency of advisors to advise students of their own gender,
also called same-gender advisorship. We use the term at two levels.
Descriptively, we report the share of an advisor's students who are of the
advisor's own gender. Analytically, because this share depends on how many women
and men are available in a subfield, we compare it with the share expected from
that subfield's gender composition, and we speak of homophily only when the
observed share exceeds the expected one. The measures are defined where they are
first used in the Results. We tested whether the excess differs from zero in
each decade of the advisor's doctoral degree using a two-sided one-sample
t-test.

All analyses were implemented in Python with the NetworkX library for network representation and analysis, and pandas and SciPy for data handling and statistical tests. 

\section{Results}
\subsection{General gender participation}
\begin{figure}[!h]
    \centering
    \includegraphics[width=6cm]{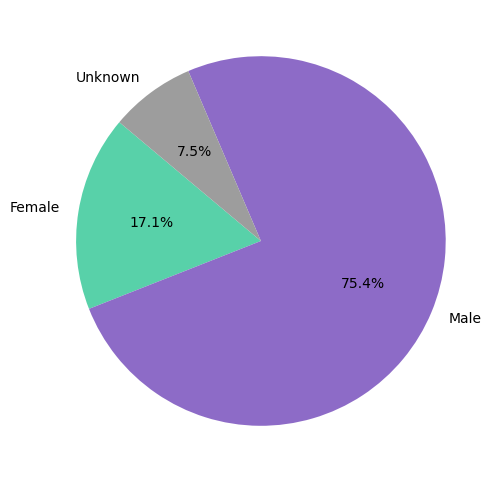}
    \caption{\textbf{General gender distribution of
    all degree recipients in the largest connected component of the MGP
    network.}}
    \label{fig:overall gender}
\end{figure}

Overall, women account for 17.1\% of degree recipients in the largest connected component. 
75.4\% are men (Fig \ref{fig:overall gender}).
This gender distribution shows that mathematics remains a highly
male-dominated field, consistent with the findings of Mihaljević-Brandt et
al.~\cite{mihaljevic2016effect}. Note that unknown records are excluded from all
gender-based analyses. 

Before 1950, women's participation in mathematics doctoral programs was minimal
but persistent. Between 1900 and 1940, the number of female students never
exceeded 30 per year, yet their share fluctuated between 4\% and 10\%. This
suggests that women have always been present in mathematics. Still, the changing ratio by year has been mostly shaped by changes in male participation rather than by the growing number of female degree recipients. 

\begin{figure}[!h]
    \centering
    \begin{subfigure}{\textwidth}
        \centering
        \includegraphics[width=\textwidth]{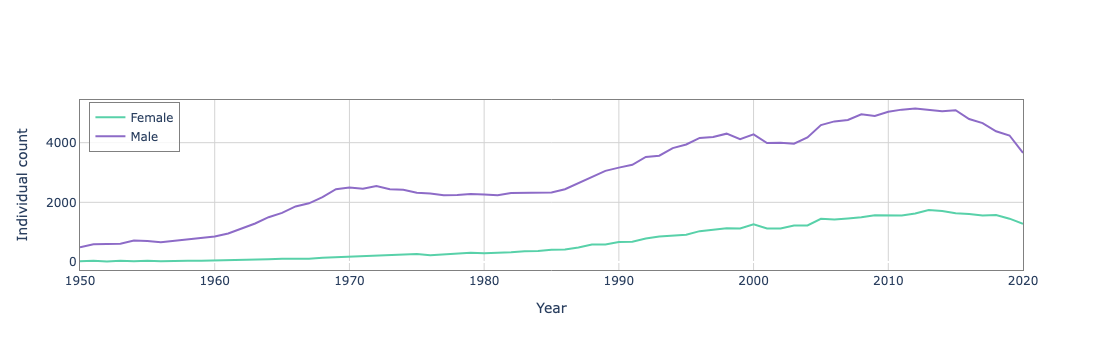}
        \caption{gender of degree recipients counted by year.}
    \end{subfigure}
    
    
    \begin{subfigure}{\textwidth}
        \centering
        \includegraphics[width=\textwidth]{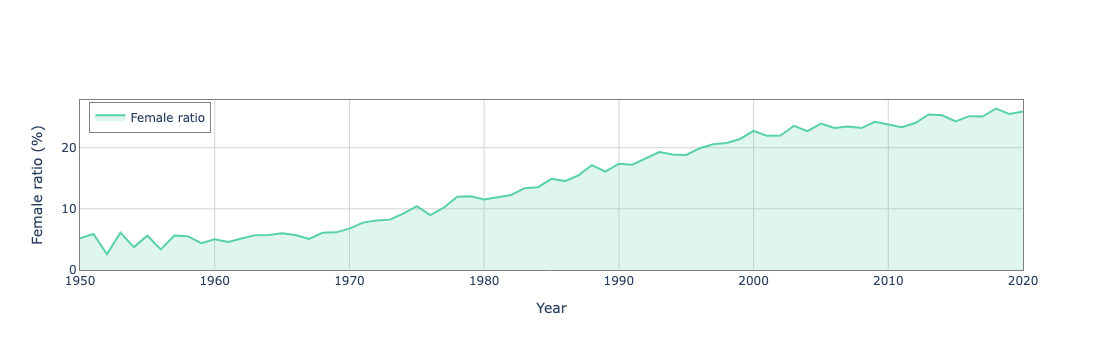}
        \caption{Female degree recipients' ratio by year.}
    \end{subfigure}
    
    
    \begin{subfigure}{\textwidth}
        \centering
        \includegraphics[width=\textwidth]{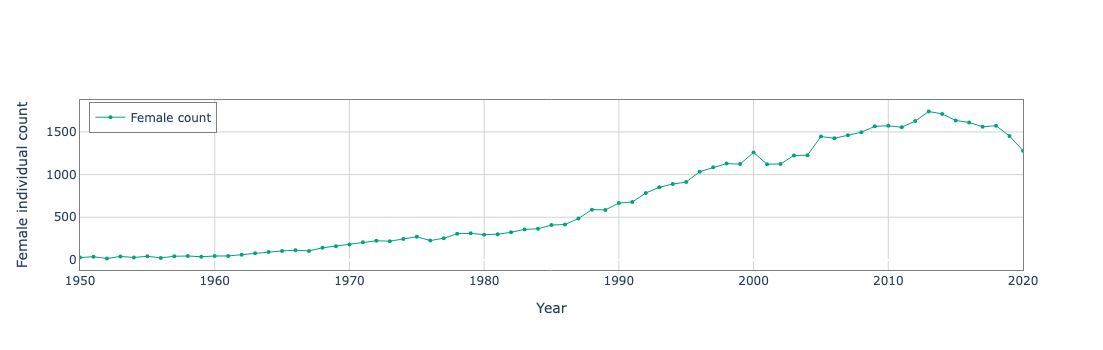}
        \caption{Female degree recipients counted by year.}
    \end{subfigure}
    
    \caption{\textbf{Gender distribution of mathematics doctoral degree recipients from 1950 to 2020. } (A) Gender of degree recipients counted by year. (B) Female degree recipients' ratio by year. (C) Female degree recipients counted by year.
    }
    \label{fig:degree award}
\end{figure}

As shown in Fig \ref{fig:degree award}, for the time range from
1950 to 2020,
while both
male and female recipient counts increased, the growth in male doctoral degrees
substantially outpaced that of female recipients, widening the absolute gap between the two groups over time. 
From 1960, both the number and share of women increased more consistently, increasing from 4.82\% in 1960 to 25.06\% by 2020 (Fig \ref{fig:degree award}B). 
This steady long-term growth indicates that
women's increasing participation reflects a real and sustained trend, not just a
statistical effect from the number of male degree recipients.

An overview of female participation since 1950 shows a sustained upward trend over the past six decades (Fig \ref{fig:degree award}C). 
From 1975 onwards, the absolute increase in the number of women has been larger and more stable.  
The only noticeable slowdown in absolute numbers
occurred in the early 21st century, though the female share continued to rise during this period. 
Although there has been an apparent decline since 2015, it most likely reflects incomplete data reporting rather than a reduction in actual participation.

\begin{figure}[!h]
    \centering
    \includegraphics[width=16cm]{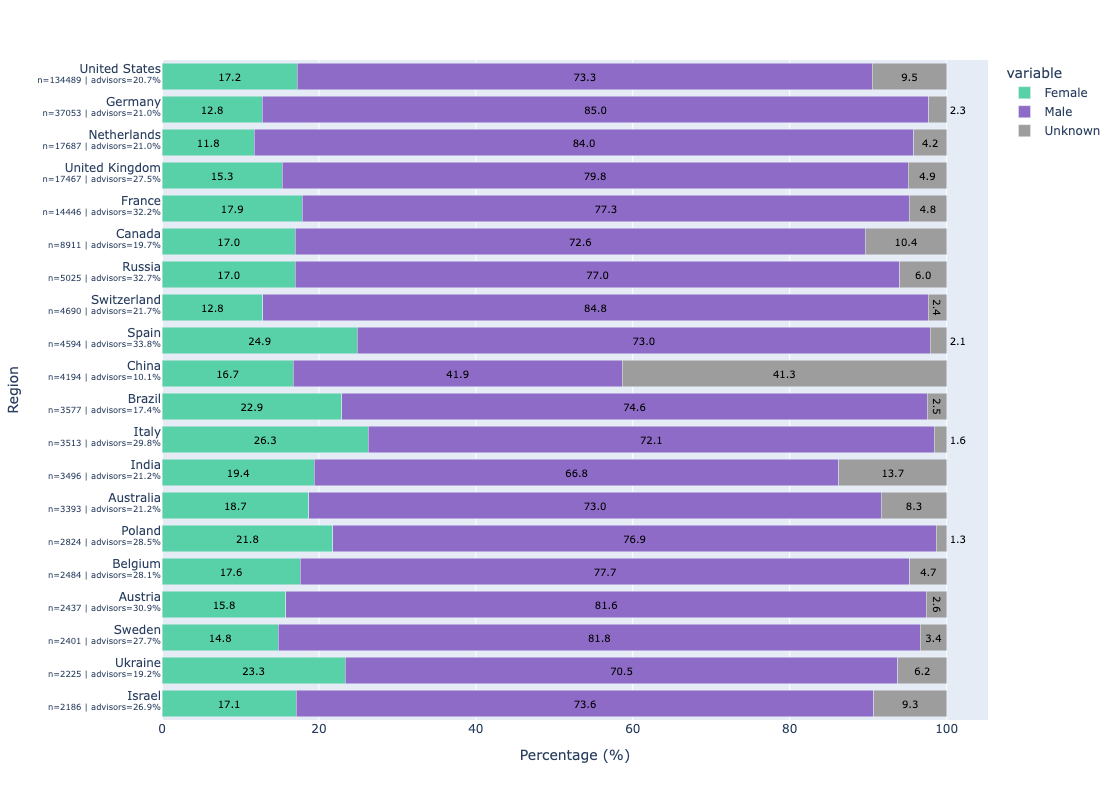}
    \caption{\textbf{Gender representation of the 20 regions with the most available
    data.} For each region, the bar shows the proportion of female, male, and
    unknown gender labels, with regions sorted in descending order by total
    number of degree recipients. Each region's label includes the total number of degree recipients and the rate of available advisors.}
    \label{fig:20 countries}
\end{figure}

To examine geographic variation, we identified the 20 regions with the most available data based on the locations of degree-granting institutions (Fig \ref{fig:20 countries}), which represent the academic origin of degree recipients rather than their actual place of origin. 
Most regions show a male-to-female ratio similar to the overall distribution,
suggesting that the gender gap observed in the full dataset is broadly
consistent across major mathematical communities. Most records
come from institutions in Western Europe and North America. China is a notable
exception. It is among the 20 regions with the most records, but 41.3\% of its
degree recipients could not be assigned a gender, compared with under 11\% in
most other regions (Fig \ref{fig:20 countries}). As a result, we cannot compare
its female share with that of other regions in the same chart. This reflects the
limitation of name-based inference for names written in non-Latin scripts
discussed in Materials and Methods \cite{sebo2022accurate, notmygender,
santamaria2018comparison}. However, this 
limitation for China does
not affect the results of this study, 
as only $1.49 \% $ of all degree recipients are recorded in China.

Beyond the 20 most represented regions, the data also reveals that some regions
have a notably higher proportion of female degree recipients. However, these
regions tend to have small total numbers of records, making them less visible in
the overall analysis  (Table \ref{table:regions of highest women ratio}). This
result suggests that the global gender gap in mathematics may not be uniform and
that certain smaller academic communities show a more balanced or even
female-led landscape.

\begin{table}[!ht]
\centering
\caption{\textbf{The top six regions with the highest female-to-male ratio.}} 

\begin{tabular}{ |c||c|c|c|c| } 
 \hline
Region & Total & Female & Male & Unknown \\ 
 \hline
 \hline
 Oman & \phantom{00}7 & 85.71\%  & 14.29\% & 0 \\ 
 \hline
 Bosnia & \phantom{0}10 & 60.00\% & 30.00\% & 10.00\%  \\ 
 \hline
 Kazakhstan & 113 & 48.67\% & 40.71\% & 10.62\% \\ 
 \hline
 Macedonia & \phantom{0}32 & 46.88\% & 50.00\% & \phantom{0}3.12\% \\ 
 \hline
 Lebanon & \phantom{0}13 & 46.15\% & 46.15\% & \phantom{0}7.69\% \\ 
 \hline
 Jordan & \phantom{0}35 & 45.71\% & 42.86\% & 11.43\% \\ 
 \hline
\end{tabular}

\begin{flushleft}Regions with no male degree recipients are excluded from this ranking to avoid a female ratio of 100\%, which would otherwise dominate the top of the list without being meaningful for comparison.
\end{flushleft}
\label{table:regions of highest women ratio}
\end{table}
\FloatBarrier

\subsection{Subfield variation}
\begin{figure}[!h]
    \centering
    \includegraphics[width=14cm]{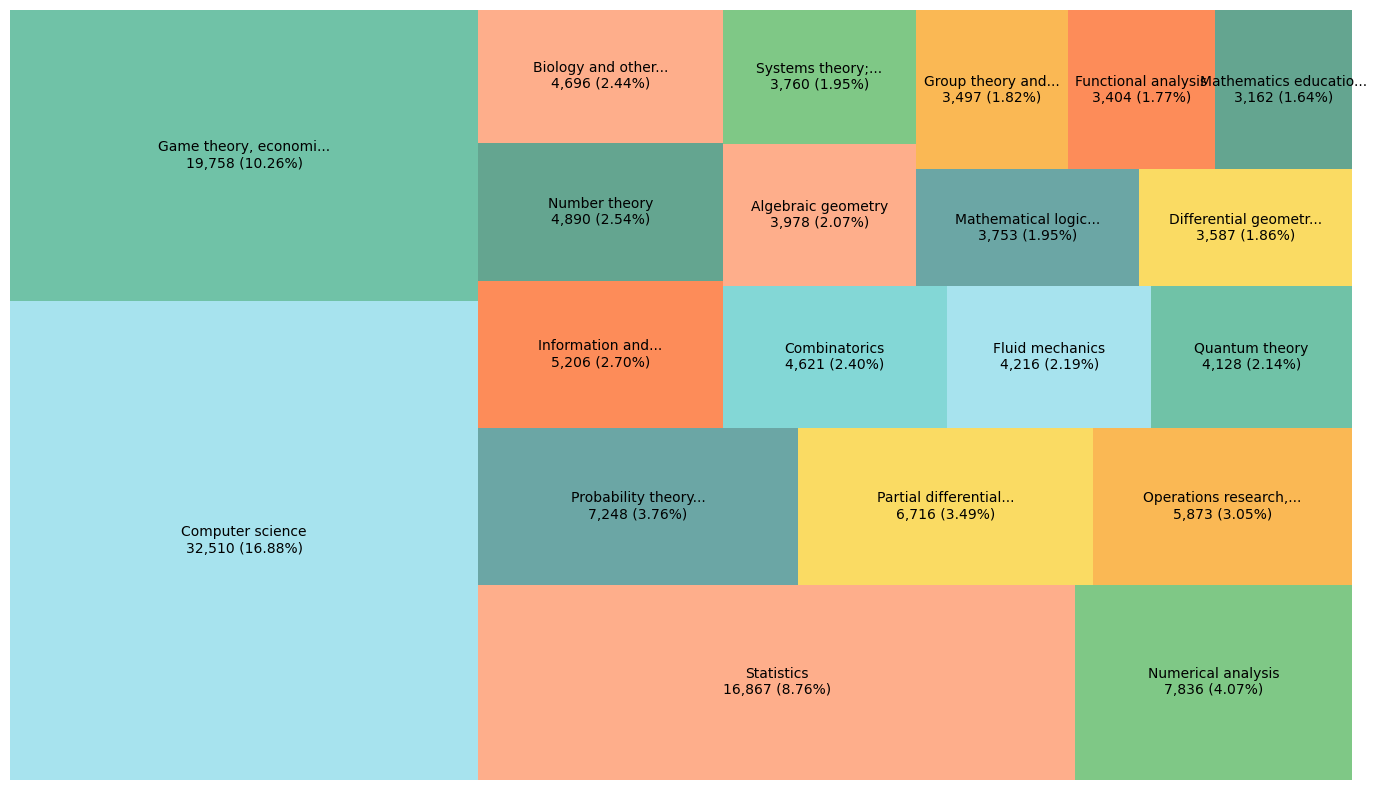}
    \caption{\textbf{The 20 subfields with the largest number of recorded degree recipients.} In this map, the area of each rectangle is proportional to the total number of degree recipients in that subfield.}
    \label{fig:top20 subjects}
\end{figure}

Besides the temporal and geographic trends, women's participation also varies across mathematical subfields. To provide an overview, Fig \ref{fig:top20 subjects} shows the 20 subfields with the largest number of recorded degree recipients, where each rectangle's area is proportional to the total number of degree recipients in that subfield. 

However, not all degree recipients in the dataset have a valid MSC code assigned. 
Only around 192,604 records (63.09\%) include valid subfield information for their dissertation. 
Among the 20 largest subfields, Computer Science accounts for 16.88\% of this subset, followed by Game Theory, Economics, Social and Behavioral Sciences (10.26\%), Statistics (8.76\%), and   Numerical Analysis (4.07\%), while the remaining subfields each represent less than 4\%. 

\begin{figure}[!h]
    \centering
    \includegraphics[width=14cm]{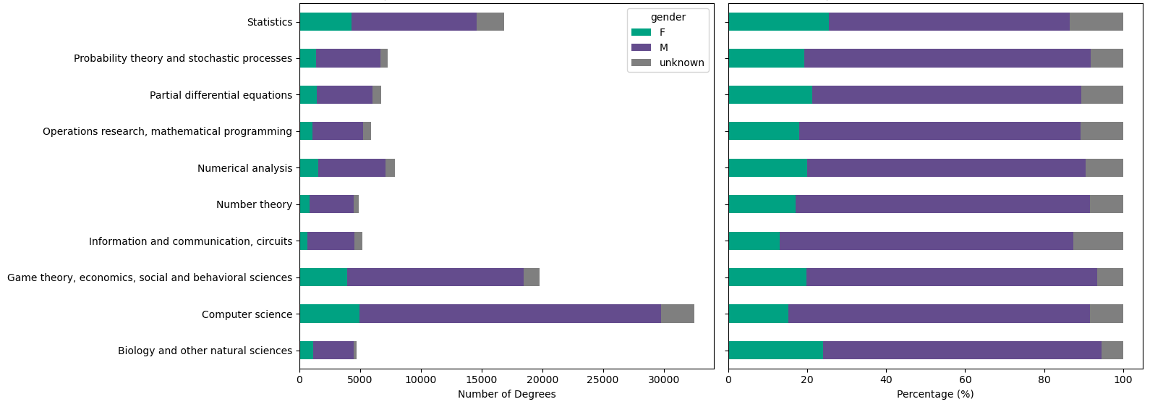}
    \caption{\textbf{Gender distribution in top 10 subfields with numbers (left) and percentages (right).}}
    \label{fig:gender in top10 subjects}
\end{figure}

A closer examination of the ten largest subfields reveals that the female ratio within each field broadly mirrors the overall distribution, ranging from 12.9\% to 25.4\% in most cases (Fig \ref{fig:gender in top10 subjects}).
This shows that in the largest and most established mathematical fields, the gender gap remains significant and does not deviate notably from the dataset’s average.
Fields such as numerical analysis, statistics, and computer science remain male-dominated despite large populations, where these areas often carry higher prestige, funding, and career mobility~\cite{xu2008gender}. 

When considering all subfields rather than just the largest ones, women's
representation shows a much more varied pattern (Fig \ref{fig:female in
subfields}). In the field of mathematics education, women account for 43.2\%,
which is close to gender balance. Most subfields fall in the range of 15\%-20\%,
suggesting a structural ceiling that persists regardless of field size or
growth. Several large and well-established subfields, such as Computer Science,
Number Theory, and Numerical Analysis, fall below 20\%. At the lower end, the
five subfields with the lowest female participation all fall below 10\% and are
heavily physics-related, including 
Statistical Mechanics,
Quantum Theory, Optics, Electromagnetic
Theory, and Mechanics of Particles and Systems. 
This suggests horizontal segregation~\cite{hill2010so}, where women and men are unevenly distributed across subfields, even as overall participation increases.

\begin{figure}[!h]
    \centering
    \includegraphics[width=14cm]{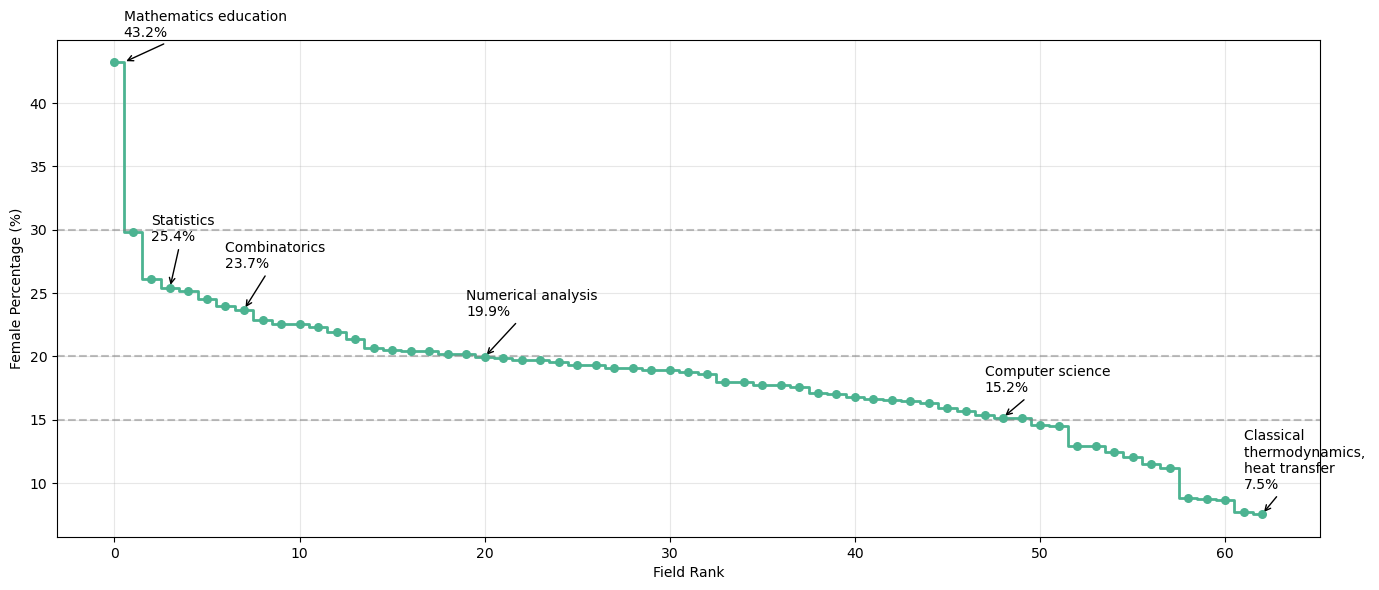}
    \caption{\textbf{Female Representation in Mathematics Fields (ordered from highest to lowest).} Each point on the graph represents one MSC two-digit subfield. Selected subfields are labeled, including those with the highest and lowest female ratios, as well as prominent fields such as Computer Science and Statistics. }
    \label{fig:female in subfields}
\end{figure}

The gender distribution is not just a descriptive imbalance. It reflects gendered sorting mechanisms within mathematics where women cluster in subfields with stronger educational, applied, or interdisciplinary orientations, while remaining underrepresented in mathematically “core” or high-status areas. This pattern mirrors broader academic labor market stratification. Mathematics education at 43.2\% stands out as the only near-balanced field. This supports long-standing gender patterns in teaching professions and a decreasing gender difference in pedagogical work. 

\subsection{Advisors' participation over time}

There are 60,080 advisors in total, 6,369 of whom are women. To analyze their long-term participation, the data are grouped into decade cohorts based on advisors' degree-receipt years, focusing on advisors with a known gender label and at least one student.

As a short historical comment, only two women who graduated before 1900 appear as advisors in the entire dataset. The first one is Sofia Vasilyevna Kovalevskaya~\cite{mactutor_kovalevskaya}, the second woman in the data, who advised one student. 
The second one is Charlotte Angas Scott~\cite{mactutor_scott}, who advised $8$ students despite many institutional obstacles in her career. Among all the female advisors on record,
Emmy Amalie Noether~\cite{mactutor_noether} has the largest female academic lineage. 
She earned her doctorate in 1907, advised $15$ doctoral students, and has more than 2000 descendants.

\begin{figure}[!h]
    \centering
    \includegraphics[width=14cm]{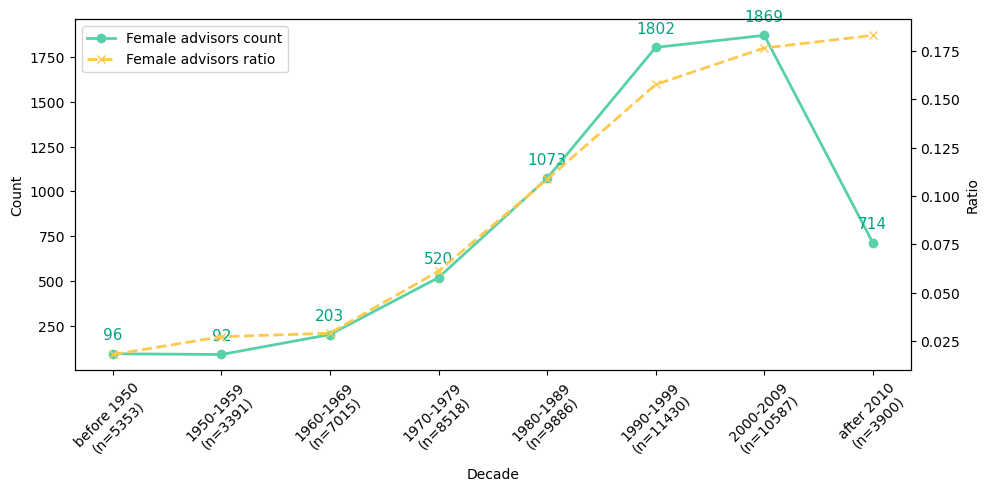}
    \caption{\textbf{The Number and Ratio of Female Advisors Across Decades.} Note that $n$ on the $x$-axis represents the total number of female and male advisors in the cohort.}
    \label{fig:female_advisor_count_ratio}
\end{figure}

The number of female advisors has grown alongside women's overall participation in mathematics (Fig \ref{fig:female_advisor_count_ratio}). However, their share reached about 18\% after 2010 slowly.
The lower count after 2010 likely reflects that degree recipients need time after their doctorates before they supervise students.
The share of female advisors (18\%) remains below that of female doctoral recipients (25\%). Women's upward career paths in math academia are slowly expanding. Cultural and social factors that shape women’s academic careers may also slow this transition \cite{Aksnes2026, Aiston2015, Doherty2015, Leisyte2016}. We discuss these in the Discussion.

\subsection{Gender homophily in advisorship}
Gender homophily is well documented in STEM and other professional fields, where it can strengthen existing gender imbalances. To examine whether this pattern is present in doctoral advisorship, we analyzed the gender composition of each advisor's student pool, restricting the analysis to advisors with a known gender label.

To measure gender homophily in advisorship, we define the {\bf homophily ratio} $R_{ho}$ for each female advisor as:
\begin{linenomath*}
\[
R_{ho} = \frac{n_{fe}}{n_{to}},
\]
\end{linenomath*}
where $n_{fe}$ is the number of female students advised by the given female advisor and
$n_{to}$ is the total number of students advised by the same advisor. If $R_{ho}
= 1$, this female advisor has advised only female students. Otherwise, if
$R_{ho} = 0$, this female advisor has advised only male students. For male advisors, the
same ratio is calculated regarding male students.

Male advisors show strong homophily in advisorship, with an 82.1\% rate. 
55.2\% of the male advisors have advised only male students throughout their career. In contrast, female advisors show the opposite pattern. On average, only 33.1\% of the students they advised are female. 
These results reveal a clear asymmetry between male and female advisors.

To determine whether this difference reflects real gender homophily or simply
the scarcity of women in mathematics, we compared each advisor's same-gender
student ratio to what would be expected based on the gender distribution in
their subfield. If no homophily exists, the proportion of same-gender students
should be close to the overall share of their gender in that subfield. A
consistently higher ratio than expected would suggest a tendency toward
same-gender advisorship.

\begin{figure}[!h]
    \centering
    \includegraphics[width=14cm]{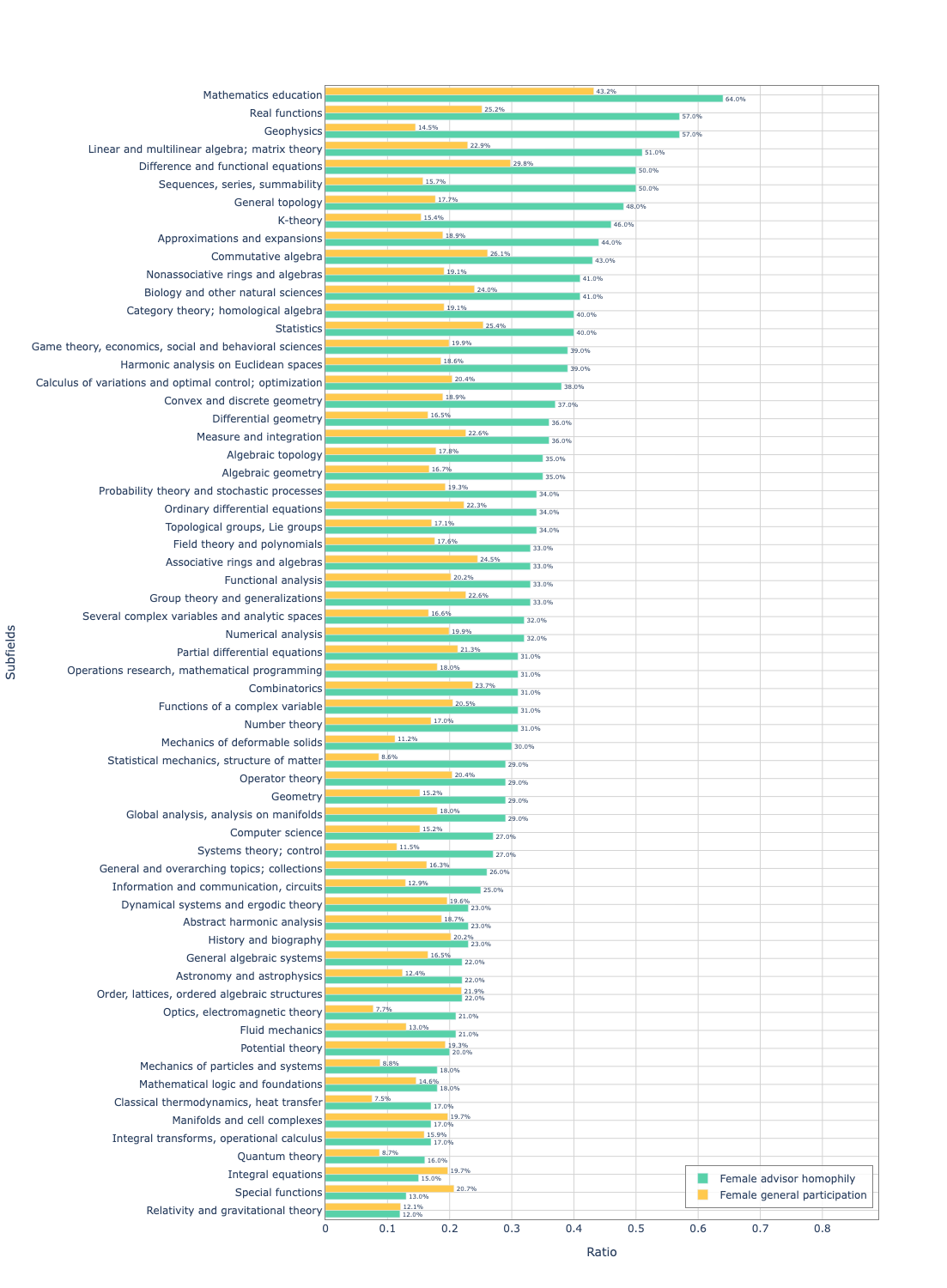}
    \caption{\textbf{Female advisors' homophily rate and female general participation by subfield.} For each mathematical subfield, ordered from highest to lowest homophily rate, the yellow bar represents the overall female participation rate, and the green bar represents the proportion of female students advised by female advisors.}
    \label{fig:homophily by subfields}
\end{figure}

We compared the proportion of female advisors advising female students with the
overall participation rate of women in each subfield to examine whether female
advisors do indeed tend to mentor students of the same gender. If no homophily
exists, these two values should be similar. As shown in Fig \ref{fig:homophily by subfields}, female advisors consistently advise a higher
proportion of female students than the general female participation rate in
their subfield would predict. This pattern holds across the majority of
subfields, suggesting that the higher same-gender ratio observed among female
advisors is not simply a reflection of how many women are available in each
field but indicates a tendency toward same-gender advisorship.

To further confirm this pattern, we calculated both the homophily excess and the normalized homophily excess for each decade from 1950 to 2010 in each subfield (Table \ref{table:homophily_excess}). The \textbf{homophily excess} $E$ is defined as:
\begin{linenomath*}
\[
E = R_{ho} - R_{ex},
\]
\end{linenomath*}
where $R_{ho}$ is the rate of female students advised by a given female advisor and
$R_{ex}$ is the expected rate of homophily, which is the share of female students among all students advised in that advisor’s subfield. 
A positive excess indicates that female advisors advise more female students
than would be expected by chance. However, the maximum achievable excess depends
on the gender distribution of the subfield. In the subfield where women
represent only 10\% of degree recipients, the excess can never exceed 10\%. To account
for this limitation, we further calculate the \textbf{normalized homophily
excess}, which rescales the excess to a range of -1 to 1:
\begin{linenomath*}
\[E_{no} = \frac{R_{ho} - R_{ex}}{1 - R_{ex}}.\]
\end{linenomath*}
Note that if $E_{no}$ has value $0$ or is negative, 
there is no homophily, and if it is $1$, we have the maximum possible
same-gender advisorship given the subfield's gender composition. If $E_{no}$ is negative, it indicates a tendency toward opposite-gender advisorship.

Table~\ref{table:homophily_excess} shows
that the homophily excess was close to zero and
statistically non-significant in the 1950s ($E$ = -0.013, p = 0.77), reflecting
the tiny number of female advisors during this period (n = 42). 
Note that small-scale
advisorships, such as advisors with fewer than two students, contribute to the large standard deviations observed across all decades, since those advisorships tend to have extreme ratios of $0$  or $1$ and enlarge the variance around the mean. 
From 1960, the excess becomes positive and grows steadily, reaching around
0.11–0.13 from the 1970s, where it remains stable rather than continuing to
grow. All results from 1970 are highly statistically significant (p $<$ 0.001).
This suggests that gender homophily in female advisorship emerged and
strengthened during the 1960s and 1970s, and has since then remained a consistent
feature of female doctoral advisorship in mathematics.
However, the raw excess alone does not consider the structural constraints of each subfield's gender distribution. The normalized excess addresses this by adjusting the excess relative to its theoretical upper bound, making it comparable across subfields and decades with different gender compositions. 
The normalized excess stabilizes at around 0.15 since the 1970s. After considering how many women are available in each subfield, the same-gender advisorship tendency shown by female advisors
is about 15\% of the maximum theoretically possible. 
Both the homophily excess and the normalized homophily excess tend to stabilize, confirming the existence of the ceiling effect. 

\begin{table}[!ht]
\centering
\caption{\textbf{Homophily excess of female advisors by decade.} }
\begin{tabular}{ |c||c|c|c|c|c|c| } 
 \hline
 Decade & N & SD & t & p & $E$ & $E_{no}$\\
 \hline \hline
 1950--1959 & \phantom{00}42 & 0.294 & \phantom{0}-0.295 & \phantom{0}0.769 & -0.013 & -0.014\\
 1960--1969 & \phantom{00}86 & 0.352 & \phantom{0}1.857 & \phantom{0}0.066 & \phantom{0}0.071 & \phantom{0}0.091 \\
 1970--1979 & \phantom{0}272 & 0.339 & \phantom{0}5.334 & $<$0.001 & \phantom{0}0.110 & \phantom{0}0.144 \\
 1980--1989 & \phantom{0}571 & 0.355 & \phantom{0}8.467 & $<$0.001 & \phantom{0}0.126 & \phantom{0}0.166 \\
 1990--1999 & \phantom{0}996 & 0.357 & \phantom{0}9.979 & $<$0.001 & \phantom{0}0.113 & \phantom{0}0.150 \\
 2000--2009 & 1290 & 0.388 & 11.281 & $<$0.001 & \phantom{0}0.122 & \phantom{0}0.157 \\
 \hline
\end{tabular}
\begin{flushleft}
$N$ is the absolute number of female advisors. $SD$ is the standard deviation. $E$ is homophily excess and $E_{no}$ is the normalized homophily excess. The values $t$ and $p$ are from a one-sample t-test of $E$ against zero.
\end{flushleft}
\label{table:homophily_excess}
\end{table}

\begin{figure}[!h]
    \centering
    \includegraphics[width=14cm]{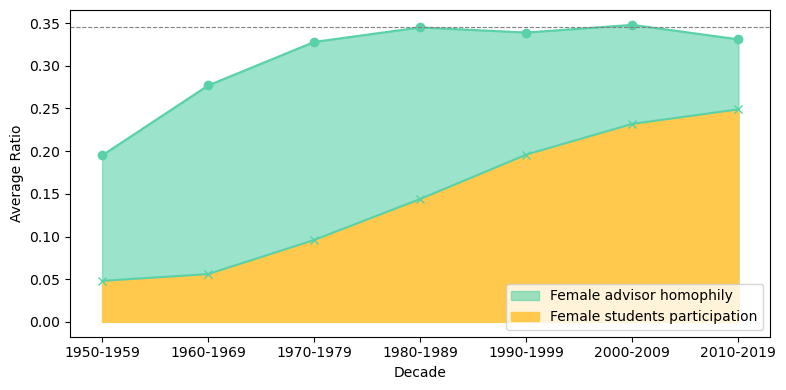}
    \caption{\textbf{Female advisors-students homophily ratio and female students ratios by decades (1950-2020). }The green line represents the female advisor-student homophily ratio, defined as the proportion of female students advised by female advisors. }
    \label{fig:female advisors homophily}
\end{figure}

While women's participation in mathematics has grown steadily over the past decades, the proportion of female advisorship homophily remains stable at around 34.5\% (Fig \ref{fig:female advisors homophily}), rather than continuing to rise in line with the increase in women’s participation in the field. This raises another question: given that more and more women are entering the field of mathematics, why has the proportion of women becoming advisors not increased accordingly?

One possible explanation is that the pool of potential female advisors remains limited. 
To become an advisor, one must first be present in the field long enough to take on doctoral students. 
In subfields with fewer female researchers, fewer female students are available to transition into advisory roles
eventually, which in turn limits the opportunity for the growth of female
homophily. If this explanation holds, we would expect subfields with a higher
proportion of women to show a smaller gap between female and male transition
rates over time.

For this purpose, we calculated the transition rate for each gender in each decade, defined as the proportion of degree recipients who go on to advise at least one doctoral student. The transition gap is the difference between female and male transition rates. A value close to zero indicates that women and men transition into advisory roles at similar rates, while a negative value indicates that women are under-represented among advisors relative to their participation in the field.

\begin{figure}[!h]
    \centering
    \includegraphics[width=12cm]{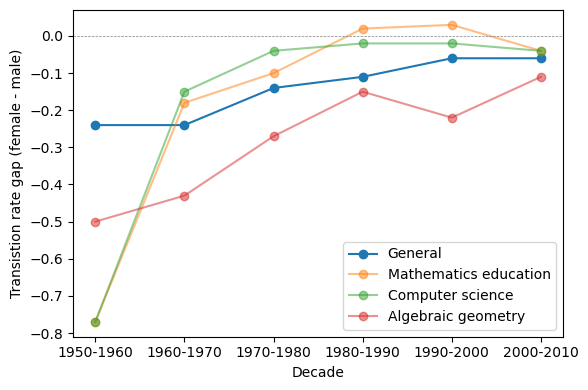}
    \caption{\textbf{Advisor rate gap by decade and subfields.} Each line shows the transition gap over time for a selected subfield.}
    \label{fig:advisor rate gap}
\end{figure}

As shown in Fig \ref{fig:advisor rate gap}, the transition gap varies
considerably across subfields. Mathematics Education has the highest ratio of
women among all subfields (Fig \ref{fig:female in subfields}), while Computer
Science has the highest absolute number of women, which is
$32510$ (Fig \ref{fig:gender in top10 subjects}). Both
fields show a transition gap that improves over time and approaches $0$ in
recent decades. In Mathematics Education, the transition gap is even larger than
$0$ in some periods.

In contrast, Algebraic Geometry is one of the top 20 fields in terms of the total number of degree recipients (Fig \ref{fig:top20 subjects}). However, both the number and proportion of women remain low, and the field shows a persistently larger gender gap than the overall average (Fig \ref{fig:female advisors homophily}). These patterns suggest that the transition of female degree recipients into advisors is probably related to their overall presence in a subfield. Where more women are available, more women become advisors, and the homophily ceiling is less constraining.

\section{Discussion}
Our study set out to examine gender patterns in doctoral advisorship in mathematics using data from the Mathematics Genealogy Project (MGP). Our findings show that women's participation in mathematics has grown steadily over the past six decades. There is still considerable imbalance along the pipeline.

\subsection{Women's representation across subfields and geographic regions}
Women's participation in mathematics has grown consistently over time, with the female ratio increasing from 4.82\% in 1960 to 25.06\% by 2020. However, this growth has not been uniform. Before 1960, the apparent fluctuations in women's share were largely driven by changes in male participation rather than an actual increase in the number of women entering the field (Fig \ref{fig:degree award}). Only from the 1960s onward did women's participation grow sustainably. 

Beyond these temporal trends, women's representation varies considerably across mathematical subfields. Women's representation ranges from 7.7\% to 43.2\% across subfields, with most of them staying in the 15-20\% range (Fig \ref{fig:female in subfields}). These similar findings suggest that the traditional paradigm of mathematical research and the academic evaluation criteria underpinning it may have internalized a certain implicit masculine culture~\cite{gonsalves2016masculinities}. This cultural bias, which emphasizes abstraction and logical deduction, often excludes women from the inner circles and gives rise to a serious 'crisis of belonging' and the 'leakage effect'~\cite{good2008problems, hill2010so}. Mathematics Education stands out as a notable exception, with a female ratio of 43.2\%. These findings suggest that the barriers women face in mathematics vary across the field and that subfield-specific factors, cultural, historical, or structural, play an important role.

Geographically, most records in our data come from institutions in Western Europe and North America. This may reflect the history of doctoral training in mathematics. The research doctorate developed in German universities in the early nineteenth century, following the founding of the University of Berlin in 1810, and later spread to other European countries and the United States~\cite{clark2019academic}. A mathematics research community in America emerged in the late nineteenth century, partly through mathematicians trained in Germany~\cite{parshall1994emergence}. This research community grew rapidly between 1920 and 1950~\cite{parshall2022new}.

Back to the statistical result, the gender ratios in most regions are broadly consistent with the overall distribution (Fig \ref{fig:20 countries}), although certain smaller academic communities exhibit a more balanced or even female-dominated composition (see Table \ref{table:regions of highest women ratio}). 
A notable exception is China, where 41.3\% of the labels are unknown. This reflects the known limitations of inferring gender from names in non-Latin naming conventions, rather than an inaccurate estimate of gender.

\subsection{Women's representation among doctoral advisors over time}
Beyond general participation, women remain underrepresented among doctoral advisors relative to their overall presence in the field. The share of female advisors has grown from less than 2\% before 1950 to 18\% after 2010 (Fig \ref{fig:female_advisor_count_ratio}). Although the growth rate has been relatively slow, it broadly reflects the general trend of increased female participation in mathematics. 

However, as mentioned in the results section, this 18\% share of female advisors remains notably lower than women's approximately 25\% share among PhD recipients over the same recent period. This gap between women's overall participation and their representation in
advisory roles suggests that the pipeline narrows further at the transition from
doctoral student to advisor. In subfields where women are not commonly found,
fewer female students are available to eventually transition into advisory
roles, which in turn limits the opportunity for women's representation among
advisors to grow. Conversely, in subfields with higher female participation, the
transition gap between male and female advisor rates narrows over time and
approaches $0$ in recent decades (Fig \ref{fig:advisor rate gap}).

These differences reflect broader mechanisms identified in gender and STEM research, including pipeline dynamics, disciplinary cultures and gatekeeping, and role model scarcity. Cultural and social conditions also shape women's academic careers, namely time away from work. Parental leave contributes to gender gaps in research productivity\cite{Aksnes2026}, and these gaps appear across countries\cite{Aiston2015}. Family decisions about geographic mobility can limit career opportunities \cite{Doherty2015}, and performance pressure and precarious academic work under New Public Management affect research output \cite{Leisyte2016}. Since advisory roles usually require a secure academic position, these factors may help explain why fewer women reach the advisor stage.

Subfields with strong theoretical or technical orientations, which are often associated with higher prestige and more competitive career structures, tend to have the lowest female participation (Fig \ref{fig:female in subfields}). In contrast, applied or education-oriented areas, which are more closely linked to teaching and communication, show substantially higher female representation. These patterns have structural implications: they shape access to resources, influence career trajectories, and affect which research agendas gain visibility. Thus, gender inequalities in mathematics are not only numerical imbalances but also part of the discipline’s organizational and epistemic structure.

\subsection{Gender homophily in doctoral advisorship}

A central finding of this study is gender homophily in mathematics doctoral advisorship. While male-dominated 
advisorship may be expected given the historical scarcity of women in the field, our analysis shows that female advisors also consistently supervise a higher proportion of female students than the subfield gender distribution would predict (Fig \ref{fig:homophily by subfields}). This pattern holds across the majority of subfields and has strengthened over time, emerging in the 1960s and remaining stable from the 1970s (Table \ref{table:homophily_excess}). These findings are consistent with Nguyen et al.~\cite{nguyen2025mind}, who identified pervasive gender homophily in mentorship networks across six STEM disciplines, and Torre et al.~\cite{torre2025uneven}, who found that homophily varies by the gender composition of the field. Our results extend these findings to the specific context of doctoral advisorship in mathematics, confirming that same-gender advisory tendencies are a persistent structural feature of the field.

Despite women's participation growing steadily over the past six decades, the homophily ratio among female advisors stabilizes at around 35\% rather than
continuing to rise alongside women's increasing presence (Fig \ref{fig:female
advisors homophily}). Our transition gap analysis suggests that the answer lies
partly in the structure of the field itself. In subfields where women are
scarce, fewer female students are available to eventually transition into
advisory roles, which in turn limits the opportunity for female homophily to
grow. This finding aligns with the research of Gaule \& Piacentini
~\cite{gaule2018advisor}, who suggested that access to female advisors is
associated with better career outcomes for female doctoral students. Moreover,
Ma et al.~\cite{ma2025does} found that female students advised by female
advisors are more likely to obtain faculty positions. 

The findings of this study have broader implications for efforts to improve
gender balance in mathematics. Our results indicate that female advisors
consistently advise more female doctoral students than expected. This suggests
that increasing the number of women in senior advisory roles may be one of the
most effective levers for attracting and retaining female students in the field.
This is consistent with the role model effect documented in the broader
literature. Bettinger and Long~\cite{bettinger2005faculty} found that the gender
of instructors influences female students' academic choices, with a positive
effect observed specifically in mathematics and statistics. Similarly, Dennehy
and Dasgupta~\cite{dennehy2017female} found that female peer mentors early in
college increased women's positive academic experiences and their retention in engineering. Together, these studies suggest that the presence of women in senior academic positions sends an important signal to junior female researchers that they belong in the field and that their academic success is possible. In this light, the ceiling effect observed in female advisor homophily is not merely a descriptive finding but a structural barrier with real consequences for
women in mathematics.

\subsection{Limitations}
This study has several limitations that should be acknowledged. 

First, the MGP's coverage is uneven across regions. Most records come from Western Europe and North America (Fig \ref{fig:20 countries}), where doctoral training in mathematics was established earliest\cite{clark2019academic} and where the database is best known\cite{jackson2007mgp}.
Besides, the MGP is a community-maintained database that is still growing. 
Its records are therefore incomplete. This incompleteness also affects our definition of an advisor; having advised at least one doctoral student may not fully capture a degree recipient's advising career if the underlying data is incomplete. Some degree recipients who advised students may be misclassified as non-advisors if their students are not in mathematics. 

Second, as discussed in the methods section, our name-based gender identification approach has inherent limitations, particularly for non-Latin naming conventions and binary gender classification. Gender labels could be assigned for 92.5\% of records in our dataset (Fig \ref{fig:overall gender}), and we do not expect the remaining unknown records to meaningfully affect our overall findings. 

\section{Conclusion} 

This study examined gender patterns in doctoral advisorship in mathematics, using the Mathematics Genealogy Project to ask why gender imbalance persists as more women earn doctorates and whether advisorship networks contribute to it.
Our findings confirm that women's participation in mathematics has grown steadily since 1950, with the female share of doctoral recipients rising from under 5\% in 1960 to 25\% in 2020.
Women's participation in mathematics is shaped by persistent forms of
horizontal segregation, with most of the subfields ranging from 15\% to 20\%.
Some subfields, e.g., statistics, have grown steadily since the 1980s, while others, e.g., physics-related subjects like quantum theory, remain largely male-dominated. 
Geographically, most regions have a gender ratio similar to the overall distribution.
In contrast, some regions with small total records have a notably higher proportion of women.
Women are also less represented among advisors than among degree recipients, at about 18\% of advisors compared with about 25\% of degree recipients, and this gap is smaller in subfields where women are more numerous. 
Female advisors, however, advise more female students than the gender composition of their subfields would predict. 
This excess emerged in the 1960s and 1970s and has remained stable since, even as women's participation continued to rise. 
Together, these results are consistent with gender imbalance in mathematics being partly self-reinforcing through advisorship networks, so efforts toward gender balance need to consider the advisor stage as well as entry into doctoral study.

\subsection*{Future Work}

This study's findings open several possibilities for future research. Extending the analysis to co-authorship networks using publication data from e.g. MathSciNet~\cite{mathscinet} would allow for a broader examination of gender patterns beyond doctoral advisorship, capturing how gender shapes collaboration throughout a mathematician's career. Combining MGP and MathSciNet data would help clarify how male and female mathematicians differ in their academic paths over time, enabling tracking of degree recipients' career trajectories after the doctorate. Finally, a comparative analysis across countries and disciplines would help determine whether the patterns observed here are universal features of mathematical academia or vary considerably depending on cultural and institutional contexts.

\section{Acknowledgements}

This study was approved by the Swedish Ethical Review Authority. We gratefully acknowledge the Mathematics Genealogy Project (MGP) for making
their data openly accessible and for their kind assistance in providing access to the data collection API used in this study. We thank Aaron Clauset and Martin Rosvall for giving us valuable suggestions at the beginning of this research. We thank Ana Maria Jaramillo and Fariba Karimi for commenting on this manuscript and for many helpful discussions. Finally, we thank Fredinah Namatovu and Jun Yu for proofreading the final version from an interdisciplinary perspective.

\bibliography{references}

@article{santamaria2018comparison,
  title={Comparison and benchmark of name-to-gender inference services},
  author={Santamar{\'\i}a, Luc{\'\i}a and Mihaljevi{\'c}, Helena},
  journal={PeerJ Computer Science},
  volume={4},
  pages={e156},
  year={2018},
  publisher={PeerJ Inc.}
}

@book{msc2020,
  title = {MSC2020-mathematics subject classification system}, 
  publisher={Mathematical Reviews},
  year={2020},
  month={Jan},
  url={https://mathscinet.ams.org/msc/pdfs/classifications2020.pdf} 
}

@article{jackson2007mgp,
  title={A labor of love: the mathematics genealogy project},
  author={Jackson, Allyn},
  journal={Notices of the AMS},
  volume={54},
  number={8},
  pages={1002-1003},
  year={2007}
}

@article{sebo2022accurate,
  title={How accurate are gender detection tools in predicting the gender for Chinese names? A study with 20,000 given names in Pinyin format},
  author={Sebo, Paul},
  journal={Journal of the Medical Library Association: JMLA},
  volume={110},
  number={2},
  pages={205},
  year={2022}
}

@article{holman2018gender,
  title={The gender gap in science: How long until women are equally represented?},
  author={Holman, Luke and Stuart-Fox, Devi and Hauser, Cindy E},
  journal={PLoS Biology},
  volume={16},
  number={4},
  pages={e2004956},
  year={2018},
  publisher={Public Library of Science}
}

@article{vanhelene2024inferring,
  title={Inferring gender from first names: Comparing the accuracy of Genderize, Gender API, and the gender R package on authors of diverse nationality},
  author={VanHelene, Alexander D and Khatri, Ishaani and Hilton, C Beau and Mishra, Sanjay and Gamsiz Uzun, Ece D and Warner, Jeremy L},
  journal={PLOS Digital Health},
  volume={3},
  number={10},
  pages={e0000456},
  year={2024},
  publisher={Public Library of Science San Francisco, CA USA}
}

@book{micheal2008gender,
  title = {List of first names and gender}, 
  author={Michael, Jörg},
  year={2007},
  url={ftp://ftp.heise.de/pub/ct/listings/0717-182.zip.} 
}

@article{mihaljevic2016effect,
  title={The effect of gender in the publication patterns in mathematics},
  author={Mihaljevi{\'c}-Brandt, Helena and Santamar{\'\i}a, Luc{\'\i}a and Tullney, Marco},
  journal={PLOS One},
  volume={11},
  number={10},
  pages={e0165367},
  year={2016},
  publisher={Public Library of Science San Francisco, CA USA}
}

@article{nguyen2025mind,
  title={Mind the Gap: Gender, Homophily and the Glass Ceiling in Academic Networks},
  author={Nguyen, Anh Duong and Jiang, Jiaming and Keller, Barbara},
  journal={Proceedings of the ACM on Human-Computer Interaction},
  volume={9},
  number={7},
  pages={1-25},
  year={2025},
  publisher={ACM New York, NY, USA}
}

@article{torre2025uneven,
  title={The uneven effects of gender parity: Trends in gender homophily in scientific publications, 1980-2019},
  author={Torre, Margarita and Prieto-Alonso, Jes{\'u}s A and Ucar, I{\~n}aki},
  journal={Social Science Research},
  volume={132},
  pages={103228},
  year={2025},
  publisher={Elsevier}
}

@misc{wmgp2026,
  title = {Mathematics Genealogy Project},
  url = {https://www.genealogy.math.ndsu.nodak.edu/index.php},
  year={2026},
  note = {Accessed: 2026-05-16}
}

@article{rua2026more,
  title={More graduated but less promoted: A dynamic perspective of the leaky pipeline of women in academic Science, Technology, Engineering, and Mathematics},
  author={Rua-Gomez, Carla and Urrea, Gloria and Cruz, Margarita and Arias-Gaviria, Jessica},
  journal={European Journal of Operational Research},
  volume = {335},
  number = {1},
  pages = {253-267},
  year={2026},
  issn = {0377-2217},
  publisher={Elsevier},
  doi = {10.1016/j.ejor.2026.03.007}
}

@article{ma2025does,
  title={Does advisor-doctor gender match help female doctoral students’ academic career development? Evidence from a top research university in China},
  author={Ma, Liping and Ye, Xiaomei and Zhang, Xinyue and Li, Xin},
  journal={Higher Education},
  volume={90},
  number={2},
  pages={301-320},
  year={2025},
  publisher={Springer}
}

@article{gaule2018advisor,
  title={An advisor like me? Advisor gender and post-graduate careers in science},
  author={Gaule, Patrick and Piacentini, Mario},
  journal={Research Policy},
  volume={47},
  number={4},
  pages={805-813},
  year={2018},
  publisher={Elsevier}
}

@book{hill2010so,
  title={Why so few? Women in science, technology, engineering, and mathematics.},
  author={Hill, Catherine and Corbett, Christianne and St Rose, Andresse},
  year={2010},
  publisher={ERIC}
}

@article{good2008problems,
  title={Problems in the pipeline: Stereotype threat and women's achievement in high-level math courses},
  author={Good, Catherine and Aronson, Joshua and Harder, Jayne Ann},
  journal={Journal of applied developmental psychology},
  volume={29},
  number={1},
  pages={17-28},
  year={2008},
  publisher={Elsevier}
}

@article{gonsalves2016masculinities,
  title={Masculinities and experimental practices in physics: The view from three case studies},
  author={Gonsalves, Allison J and Danielsson, Anna and Pettersson, Helena},
  journal={Physical review physics education research},
  volume={12},
  number={2},
  pages={020120},
  year={2016},
  publisher={APS}
}

@article{xu2008gender,
  title={Gender disparity in STEM disciplines: A study of faculty attrition and turnover intentions},
  author={Xu, Yonghong Jade},
  journal={Research in higher education},
  volume={49},
  number={7},
  pages={607-624},
  year={2008},
  publisher={Springer}
}

@misc{mactutor_noether, 
    author = {{MacTutor History of Mathematics Archive}}, 
    title = {{Emmy Amalie Noether}}, 
    year = {2026}, 
    url = {https://mathshistory.st-andrews.ac.uk/Biographies/Noether_Emmy}, 
    urldate = {2026-08-18} 
}

@misc{mactutor_scott,
  author  = {{MacTutor History of Mathematics Archive}},
  title   = {{Charlotte Angas Scott}},
  year    = {2015},
  url     = {https://mathshistory.st-andrews.ac.uk/Biographies/Scott/},
  urldate = {2026-08-18}
}

@misc{mactutor_kovalevskaya,
  author  = {{MacTutor History of Mathematics Archive}},
  title   = {{Sofia Vasilyevna Kovalevskaya}},
  year = {2021},
  url     = {https://mathshistory.st-andrews.ac.uk/Biographies/Kovalevskaya/},
  urldate = {2026-08-18}
}

@article{dennehy2017female,
  title={Female peer mentors early in college increase women’s positive academic experiences and retention in engineering},
  author={Dennehy, Tara C and Dasgupta, Nilanjana},
  journal={Proceedings of the National Academy of Sciences},
  volume={114},
  number={23},
  pages={5964-5969},
  year={2017},
  publisher={National Academy of Sciences}
}

@article{bettinger2005faculty,
  title={Do faculty serve as role models? The impact of instructor gender on female students},
  author={Bettinger, Eric P and Long, Bridget Terry},
  journal={American Economic Review},
  volume={95},
  number={2},
  pages={152-157},
  year={2005},
  publisher={American Economic Association}
}

@misc{mathscinet,
  author       = {{American Mathematical Society}},
  title        = {MathSciNet: Mathematical Reviews on the Web},
  url = {https://mathscinet.ams.org/mathscinet/},
  year={2026},
  note         = {Accessed: 2026-09-11}
}

@Manual{Mullen2021gender,
  title = {gender: Predict Gender from Names Using Historical Data},
  author = {Lincoln Mullen},
  year = {2021},
  note = {R package version 0.6.0},
  url = {https://github.com/lmullen/gender},
}

@misc{genderize2026,
  author = {{Genderize\dotchar{}io}},
  title  = {Predict the gender of a person given their name},
  year   = {2026},
  url    = {https://genderize.io},
  note   = {Accessed: 2026-05-16}
}

@misc{genderapi2026,
  author = {{Gender-API\dotchar{}com}},
  title  = {Gender-API.com: Gender Detection API},
  year   = {2026},
  url    = {https://gender-api.com/},
  note   = {Accessed: 2026-08-18}
}

@misc{genderguesser, 
    author = {{Gender Guesser}}, 
    title = {Gender Guesser: Guess the Gender of a Name}, 
    year   = {2016},
    url = {https://pypi.org/project/gender-guesser/}, 
    note = {Accessed: 2026-08-20} }

@misc{nameapi, 
    author = {{NameAPI}}, 
    title = {NameAPI: Intelligence in Names}, 
    url = {https://www.nameapi.org/}, 
    year   = {2026},
    note = {Accessed: 2026-08-20} }

@misc{namsor, 
    author = {{NamSor}}, 
    title = {NamSor: Name Analysis}, 
    url = {https://namsor.app/}, 
    year   = {2026},
    note = {Accessed: 2026-08-20} }

@misc{notmygender,
  title   = {Not My Gender},
  url     = {https://vis.csh.ac.at/notmygender/},
  year   = {2025},
  note = {Accessed: 2026-10-03}
}

@article{Aksnes2026,
  author  = {Aksnes, Dag W. and Nygaard, Lynn P. and Reiling, Rune B.},
  title   = {A matter of time? {H}ow absence from work affects gender gaps in research productivity},
  journal = {Higher Education},
  volume  = {91},
  pages   = {1487--1502},
  year    = {2026},
  doi     = {10.1007/s10734-025-01481-5}
}

@article{Aiston2015,
  author  = {Aiston, Sarah Jane and Jung, Jisun},
  title   = {Women academics and research productivity: an international comparison},
  journal = {Gender and Education},
  volume  = {27},
  number  = {3},
  pages   = {205--220},
  year    = {2015},
  doi     = {10.1080/09540253.2015.1024617}
}

@book{Doherty2015,
  author    = {Doherty, Catherine and Patton, Wendy and Shield, Paul},
  title     = {Family Mobility: Reconciling Career Opportunities and Educational Strategy},
  publisher = {Routledge},
  address   = {London and New York},
  year      = {2015}
}

@article{Leisyte2016,
  author  = {Leisyte, Liudvika},
  title   = {New public management and research productivity -- a precarious state of affairs of academic work in the {N}etherlands},
  journal = {Studies in Higher Education},
  volume  = {41},
  number  = {5},
  pages   = {828--846},
  year    = {2016},
  doi     = {10.1080/03075079.2016.1147721}
}

@book{clark2019academic,
  title={Academic charisma and the origins of the research university},
  author={Clark, William},
  year={2006},
  publisher={University of Chicago Press},
  doi={10.7208/9780226109237}
}

@book{parshall1994emergence,
  title={The emergence of the American mathematical research community, 1876-1900: JJ Sylvester, Felix Klein, and EH Moore},
  author={Parshall, Karen Hunger and Rowe, David E},
  volume={8},
  year={1994},
  publisher={American Mathematical Soc.}
}

@book{parshall2022new,
  title={The new era in American mathematics, 1920--1950},
  author={Parshall, Karen Hunger},
  year={2022},
  publisher={Princeton university press}
}

\end{document}